%% file: main.tex
\documentclass[11pt,a4paper]{article}
\usepackage[margin=24mm]{geometry}
\usepackage{amsmath,amssymb,amsthm,booktabs,graphicx}
\usepackage{tikz}
\definecolor{ink}{HTML}{203F65}
\definecolor{sea}{HTML}{007F78}
\usepackage[round,authoryear]{natbib}
\usepackage[hidelinks]{hyperref}
\newtheorem{proposition}{Proposition}
\newtheorem{corollary}[proposition]{Corollary}
\newcommand{\E}{\mathbb E}
\newcommand{\dd}{\delta}
\newcommand{\doi}[1]{\href{https://doi.org/#1}{doi:#1}}
\title{\textbf{What Prediction Error Leaves Out}\\[4pt]
\large Computational tractability and the representation of visual relations}
\author{Rakesh Sengupta\\[3pt]\small Computational Cognition Laboratory, School of Interwoven Arts and Sciences\\
\small Krea University, Sri City, India\\\small\texttt{rakesh.sengupta@krea.edu.in}}
\date{}
\begin{document}
\maketitle
\begin{abstract}
Two line segments may be tilted in the same or in opposite directions. Would an observer be equally accurate in comparing their orientations if the two line segments were selected simultaneously or one after the other? In the present work, we address this question using a simple hierarchical model of visual selection. We vary the number of cued stimuli associated with each branch of the hierarchy. Each branch can select one stimulus at a time. When the orientations change during a trial, the first line segment may have changed its orientation by the time the second one is selected. We show that two displays can give rise to the same overall prediction error and the same minimum variational free energy, although accuracy on a four-item parity task is 77.44\% in one condition and 50\% in the other. We further examine how the outcome of a comparison is represented. For instance, one can be fairly certain that two stimuli have the same orientation without knowing the orientation of either stimulus. We derive the conditions under which this information is lost on representing the two orientations independently. Our results suggest that in order to account for performance on a given task, we need to specify how the stimuli are selected and how the relation between them is represented.
\end{abstract}

\section{Introduction}
Consider a display consisting of four line segments, each tilted either to the left or to the right. Two of the line segments are cued and the observer is asked to indicate whether they are tilted in the same direction. Let us assume that the observer can discriminate between the two orientations of each line segment without making any error. Would the observer be equally accurate in comparing the orientations of any two line segments in the display?

This would depend, among other things, on how the two stimuli are selected. For instance, let us consider two branches of a visual hierarchy, each of which can select one stimulus at a time. We refer to one such cycle of selection as a pass. If the two cued stimuli are processed along different branches, both can be selected in a single pass. If they are processed along the same branch, we would require at least two passes. In the latter case, increasing the duration of presentation should improve performance. However, if the orientation of a stimulus changes during the course of a trial, the orientation of the first stimulus may have changed by the time the second one is selected.

\subsection{Visual search and the time available for selection}
A similar problem arises in visual search. Let us consider a display of six items, three associated with each of the two branches. A cue indicates four possible locations of a target. In one condition, two locations on each branch are cued. In the other condition, three locations on one branch and one on the other are cued. The display is presented for a duration corresponding to two passes.

In both conditions the observer can examine four items. In the first condition all four cued locations can be examined. In the second condition only two of the three cued locations on the same branch can be examined. Thus, keeping the display size, the number of cued locations and the duration of presentation constant, we can vary the number of relevant items available to the observer.

\subsection{Computational complexity and visual selection}
\Citet{rooij} has argued that in developing a computational account of a cognitive process we need to consider whether the proposed computation can be carried out with the resources available to the organism. In the case of a fixed-parameter tractable problem, the running time can be expressed as $f(p)n^c$, where $n$ is the input size, $f$ is a computable function of a parameter $p$ and $c$ is independent of $p$. It is therefore important to identify the parameter in question and the range of values it takes for a given task.

In the context of visual search, \citet{search} showed how the complexity of the problem depends on the information available regarding the target. In his formulation, bottom-up search is NP-complete in image size, whereas the task-directed search can be carried out in linear time in the number of display items. These results pertain to the search problems as defined in that study.

In the present work, we consider a simpler case in which the target locations have already been cued. Given the number of cued locations associated with each branch, we can readily calculate the minimum number of passes required. The question of interest here is whether these passes can be completed within the presentation time on a given trial. This allows us to study a constraint on an individual comparison even when the computation involved in determining the number of passes is quite simple.

For a display of $n$ items there are $2^n-n-1$ possible subsets containing two or more items. This gives us the number of ways in which items can be grouped for comparison. It does not imply that all these groups have to be examined. In our example the cue specifies the group to be considered. How a particular group is selected in the absence of a cue is a more general problem.

\subsection{Selection of stimuli for comparison}
In the Selective Tuning model of attention, selection is brought about by competition at different levels of the visual hierarchy \citep{tsotsos}. The time course of recurrent processing has also been studied in relation to the development of an inhibitory surround around the focus of attention \citep{boehler}. \citet{abadi} have modeled winner-take-all selection in terms of free energy minimization. In their model, the prior assumption that a particular location is occupied by a single object gives rise to competition. The model accounts for the increase in recognition time when a second object is presented along with the first.

In the orientation discrimination task discussed above, selection of either of the two stimuli alone would be of little use. The observer has to compare the two orientations. We use the term \emph{process-based relationality} to refer to the dependence of this comparison on the processes by which the two stimuli are brought together. For instance, the two line segments may be parallel throughout a trial, although the observer may not have had sufficient time to select both of them.

Following the idea of selecting a path through the hierarchy in Selective Tuning, we assume that one item can be selected per branch in each pass. This is a simplifying assumption of the present model. We first study the effect of this assumption on visual search and on the comparison of changing stimuli. We then examine how much of the information regarding the comparison is retained when the individual features are represented independently. Finally, we discuss the implications of these results for an account of visual selection based on the minimization of free energy.

\section{Number of passes required for visual search}
Let $Q$ be the cued set of $k$ candidate sites. A fixed map $g$ assigns each site to one of $b$ branches. Write
\[
 n_j=|\{i\in Q:g(i)=j\}|,\qquad L=\max_j n_j,\qquad
 M_D=\sum_j\min(n_j,D).
\]
We assume that different branches operate in parallel. During a pass, each branch can provide information about a single location associated with it. A location cannot be reassigned to another branch. We also assume that the selection of a location does not provide any information about the features at the remaining locations.

\begin{proposition}[A sharp bound on access]\label{coverage}
At most $M_D$ different candidates can be inspected in $D$ passes, and this number is attainable. Exhaustive access requires exactly $L$ passes. The same bound holds for worst-case error-free detection of a single target that may be absent.
\end{proposition}
\begin{proof}
Branch $j$ can supply at most $\min(n_j,D)$ relevant reports. Reading distinct candidates on each branch until it is exhausted attains the sum. On an all-negative search path, any uninspected candidate could contain the only target without changing that path. A rule required to be correct both on absence and on every possible singleton must therefore exhaust the candidates. Exhaustion suffices.
\end{proof}

Let us assume that the target is absent on half the trials. On the remaining trials it is equally likely to occur at any one of the $k$ cued locations. If the target is detected, the observer responds that it is present. If $m$ different locations have been examined without detecting the target, the probability, prior to inspection, that the target is at one of the remaining locations is $(k-m)/(2k)$. This is at most the probability of a target-absent trial. Consequently, in the absence of measurement error, the best response following $m$ negative observations is to report that the target is absent. The overall accuracy is therefore
\begin{equation}
 P_{\rm search}^*(D)=\tfrac12+\frac{M_D}{2k}.
 \label{searchacc}
\end{equation}
Since all responses prior to detecting the target are negative, changing the order of search on the basis of these responses does not improve accuracy. For the six-item display discussed earlier, the predicted accuracies after two passes are $1$ and $7/8$. With three passes, accuracy is $1$ in both conditions. Thus, we would miss the effect of grouping the cued locations if we used only the longer presentation duration.

\paragraph{Average number of items per branch.}
It may appear that it is sufficient to have $k\le bD$. Consider, however, $k$ cued items and $b=k$ branches, each capable of accommodating all $k$ items. If one item is assigned to each branch, a single pass is sufficient. If all the items are assigned to the same branch, $k$ passes are required. The average number of cued items per branch is one in both cases. Once the locations have been cued, adding distractors need not increase the number of passes. The time taken to locate the cue, assign priorities and traverse the hierarchy may still increase with display size.

\section{A hierarchical model of visual selection}
\subsection{Stimuli and task}
We use $+1$ and $-1$ to represent the two directions of tilt. The orientation $X_i(t)$ at location $i$ changes independently of the orientations at the other locations. We model these changes by a stationary symmetric two-state Markov process with correlation time $\tau_i>0$. The probability of a change in sign between two observations separated by an interval $d\ge0$ is given by
\begin{equation}
 p_i(d)=\frac{1-\exp(-d/\tau_i)}2.
 \label{flip}
\end{equation}
At a common deadline $T$, the target is
\begin{equation}
 R_T=\prod_{i=1}^{k}X_i(T).
\end{equation}
For a pair of stimuli, $R_T=+1$ indicates that both are tilted in the same direction and $R_T=-1$ indicates that they are tilted in opposite directions. We extend this task to $k$ items by asking whether the number of negative signs is even or odd. This is referred to as parity. We use parity since it allows us to study the effect of leaving out even a single item. Later we consider other tasks for which a partial view of the display can be useful.

\subsection{Selection of an item in the hierarchy}
Let us assume that two populations of neurons at a given location respond preferentially to the two orientations. The sign of the difference in their activities gives us the orientation at that location. We assign a priority to each location depending on the task. Within a branch the locations are arranged as the leaves of a binary tree. At each level the larger of two priorities is passed on to the next level. Once the location with the highest priority has been selected, we trace the path back to this location and record its orientation. The selected location is then suppressed so that another location can be selected in the next pass.

In our simulations, the priority assigned to a location is independent of its orientation. We can therefore determine the order of selection before generating the sequence of orientations. This assumption is important. For instance, a leftward tilt always had priority over a rightward tilt, the order of selection could itself provide information about the orientations.

Let $\dd$ be the time taken for a single pass. The orientation is sampled at the beginning of the pass and is available for comparison at the end of the pass. Thus, for a presentation duration $T=D\dd$, the last sample is taken at $T-\dd$. Unless otherwise stated, the duration is known in advance. On branch $j$ we use the last $\min(n_j,D)$ passes for the cued locations. Distractors can be selected during the earlier passes to equate the total number of items sampled in the two conditions. Each cued location is sampled at most once. We assume that a sampled orientation is retained without error and that the comparison takes negligible time. A common additional delay $d_c$ in making the comparison increases the age of each sample by $d_c$.

\input{diagrams/routes}
As shown in Fig.~\ref{routesdiagram}, the same number of items is sampled in the two conditions. However, when both cued items are on the same branch, the orientation of one of the items has to be sampled earlier.

\paragraph{Storage of the selected items.}
In order to determine parity we can multiply the signs as and when they are available. We then need to store only the current product. Thus, a limitation on the number of stimuli that can be selected within a given time need not imply a corresponding limitation on the number of items that can be stored. The predictions would change if a branch could transmit the product of several signs in one pass or if all the orientations were stored simultaneously.

\section{Effect of presentation duration and changes in orientation}
\begin{proposition}[Accuracy from a dated set of reads]\label{accuracy}
Let a fixed schedule read target $i$ at $t_i$, with age $a_i=T-t_i$. The measurement $Y_i$ independently reverses the sign with probability $\epsilon_i\in[0,1/2]$. Put
\[
 r_i=(1-2\epsilon_i)\exp(-a_i/\tau_i).
\]
The Bayes accuracy of the parity decision from the selected signs is
\begin{equation}
 P_{\rm rel}=\frac12\left(1+\prod_i r_i\right).
 \label{acc}
\end{equation}
If any required sign remains unobserved the accuracy is $1/2$.
\end{proposition}
\begin{proof}
By symmetry $\E[X_i(T)\mid Y_i]=r_iY_i$. Independence gives
$\E[R_T\mid Y]=\prod_i r_iY_i$. For a binary target the more probable answer has conditional probability $(1+|\E[R_T\mid Y]|)/2$. An unread independent fair sign has conditional mean zero.
\end{proof}

We use the age of a sample \citep{age} to denote the time elapsed between sampling the orientation and making the comparison. For instance, if two stimuli are selected in successive passes, the information regarding the first stimulus is older by $\dd$. Equation~\eqref{acc} gives the accuracy based on the samples available for comparison. Other units in the hierarchy may still represent the current orientations accurately.

\begin{corollary}[Optimal order within a route]\label{order}
With positive reliabilities and fixed branch membership, use the latest feasible slots and read rapidly changing features last. For equal $\tau_i=\tau$ and perfect local measurements,
\begin{equation}
 -\ln(2P_{\rm rel}-1)=\frac{\dd}{\tau}\sum_{j=1}^b\frac{n_j(n_j+1)}2,
 \qquad \max_j n_j\le D.
 \label{loads}
\end{equation}
If a branch exceeds capacity the best parity decision is at chance.
\end{corollary}
\begin{proof}
Maximising Eq.~\eqref{acc} minimizes $\sum_i a_i/\tau_i$. Moving a read to a later empty slot helps. If $a_i>a_m$ and $1/\tau_i>1/\tau_m$, swapping the two reads within a branch lowers this sum by $(a_i-a_m)(1/\tau_i-1/\tau_m)$. The ages on branch $j$ are $\dd,2\dd,\ldots,n_j\dd$. Summing proves Eq.~\eqref{loads}.
\end{proof}

\paragraph{Comparison of two orientations.}
With two cued items on separate routes, $a_1=a_2=\dd$ and $\tau=10\dd$, so Eq.~\eqref{acc} gives $(1+\exp(-0.2))/2=0.90937$. A shared route cannot complete the pair in one pass. A second pass allows it to do so, but the ages are now $\dd$ and $2\dd$ and accuracy is $0.87041$. Separate routes can still wait until the last pass and achieve $0.90937$.

\subsection{Effect of uncertainty in presentation duration}\label{timing}
Suppose instead that the display ends after one pass with probability $p$ and otherwise after two, independently of the signs. The observer learns of continuation only after the first pass. Keep the one-read rule, perfect measurements and equal rates. Put $u=\exp(-2\delta/\tau)$. On separate routes the observer can read both items immediately or wait. Averaging the excess over chance in Eq.~\eqref{acc} gives
\begin{align}
 P_{\rm early}-\tfrac12&=\tfrac12[pu+(1-p)u^2],\\
 P_{\rm late}-\tfrac12&=\tfrac12(1-p)u .
\end{align}
Selecting one item in each pass gives an accuracy of $(1-p)u^{3/2}/2$ above chance. We can do at least as well by waiting to sample both items in the second pass. The orientation of the first item gives us no information regarding the reliability of the second. Any random choice between the two orders gives a weighted average of their accuracies. Comparing the two expressions above, we find that it is preferable to select both items in the first pass, or equally good to do so, when
\begin{equation}
 p\ge p_*=\frac{1-u}{2-u}.
 \label{timingcut}
\end{equation}
For $\tau=10\delta$, we get $p_*=0.15345$. Thus, if the two durations are equally probable, it is preferable to select both items in the first pass when they are on separate branches. Let us now consider only the trials on which the display remains visible for two passes. In this case the accuracy for separate branches is $(1+u^2)/2=0.83516$. On the same branch the two items have to be selected successively and the accuracy is $(1+u^{3/2})/2=0.87041$. Interestingly, on the longer trials the observer would perform better when both items are on the same branch, although the average accuracy across durations is higher for separate branches. This reversal depends on our assumption that an item is sampled only once. If repeated sampling were allowed, both items on separate branches could be sampled again in the second pass.

\subsection{Effect of redistributing the cued items}
Return to a known deadline and the latest feasible schedule.
For the same targets and the same per-feature errors, transfer one item from a branch of load $n$ to another of load $m$, with $n>m+1$. If both schedules are feasible and the rates are equal, then
\begin{equation}
 \ln\frac{2P_{\rm after}-1}{2P_{\rm before}-1}
     =\frac{\dd}{\tau}(n-m-1).
 \label{contrast}
\end{equation}
We obtain this expression by taking the difference between the two sums in Eq.~\eqref{loads}. For accuracies above chance, the effects of fixed measurement errors and a common delay cancel out in the ratio. It follows that accuracy is highest when the numbers of cued items on the different branches are as nearly equal as possible. For instance, the magnitudes of the exponents for $k$ items on one branch and for one item on each of $k$ branches are $k(k+1)\dd/(2\tau)$ and $k\dd/\tau$, respectively. This result depends on the assumption that the items are selected individually prior to the comparison.

\paragraph{Selection from a stored display.}
Suppose all the orientations are stored at the beginning of the trial, i.e., at $T-D\dd$, and the items are subsequently selected from this stored display. Provided all the cued items can be selected, the age of each sample is now $D\dd$. We would therefore expect the difference between the two conditions to disappear. Overall accuracy need not improve since the orientations in the display may have changed in the meantime.

\begin{figure}[!htbp]
\centering\includegraphics[width=\linewidth]{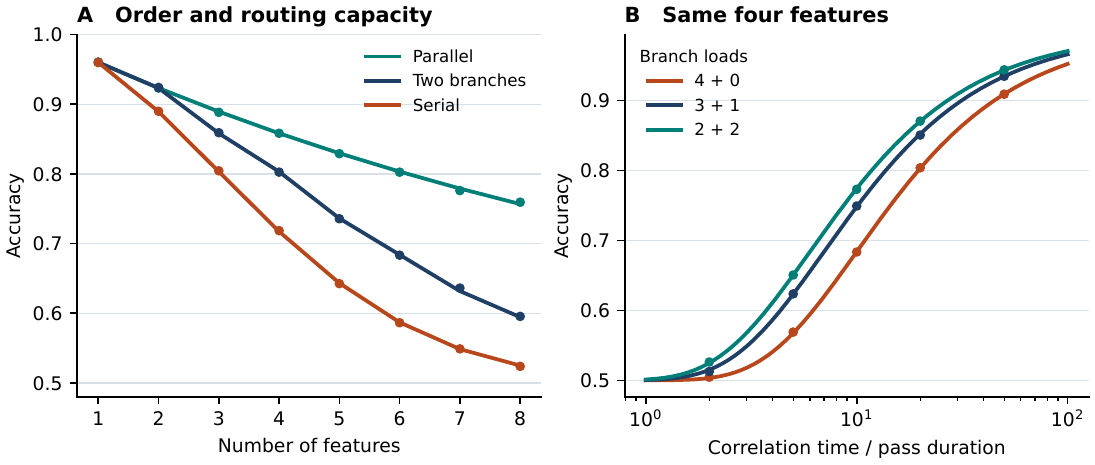}
\caption{Effect of the order of selection (A) and the distribution of items across branches (B) on accuracy. The lines indicate the analytical predictions and each point represents 100,000 simulated trials. In A, $\tau=12\dd$ and $D=8$. In B, $k=D=4$. In the $4+0$ condition all four items are selected on one branch.}
\label{routing}
\end{figure}

\section{Prediction error and accuracy of comparison}
\subsection{Effect of the distribution of cued locations}\label{matched}
Let us consider the six-item display once again. The orientations at all six locations change independently with the same correlation time $\tau$. Only the orientations at the four cued locations $Q=\{1,2,3,4\}$ are relevant for the parity judgment. The orientations at locations 5 and 6 have the same statistical properties as those at the cued locations. In the following table we list the locations on each branch starting with the last item to be sampled. For $D=1,2$ or 3 passes we take the first $D$ entries in each column and sample them in reverse order.
\begin{center}
\begin{tabular}{@{}lccc@{}}
\toprule
Layout & Branch 1 & Branch 2 & Required passes $L$\\
\midrule
Balanced & $1,2,5$ & $3,4,6$ & 2\\
Concentrated & $1,2,3$ & $4,5,6$ & 3\\
\bottomrule
\end{tabular}
\end{center}
In the balanced condition, items 2 and 4 are selected in the first pass and items 1 and 3 in the second pass. In the concentrated condition, the corresponding pairs are 2 and 5, and 1 and 4. In both cases we select as many cued items as possible and select them as late as possible. In the second condition item 5 is a distractor. Its inclusion equates the total number of samples in the two conditions, although it gives us no information regarding item 3. The same arrangement can be obtained by keeping the branches fixed and changing the locations that are cued.

\begin{proposition}[Loss of the deadline distinction]\label{loss}
For the two conditions described above, the sequence of local prediction errors (innovations) has the same distribution once the location labels have been removed. For a common prior mean of zero and variance of one, the sum of the squared prediction errors is the same on every trial. The total posterior squared-error risk for the six orientations at the end of the trial is also the same for each duration. However, for $D=2$, the difference in the maximum accuracy of the parity judgment is $\tfrac12\exp(-6\dd/\tau)$.
\end{proposition}
\begin{proof}
Each read is of a distinct independent fair sign. Its conditional mean before observation is zero. Stripping off the location labels leaves $2D$ independent fair signs under either schedule. Each squared innovation equals one. For a sign read $a$ time units before the terminal state, posterior variance is $1-\exp(-2a/\tau)$, regardless of the observed sign. An unread sign contributes one. Total conditional squared-error risk is therefore
\begin{equation}
 E_D=6-2\sum_{\ell=1}^D\exp(-2\ell\dd/\tau).
 \label{risk}
\end{equation}
This equality holds at each prefix as well, using the ages of the reads so far. The balanced schedule covers the four targets with ages $\dd,\dd,2\dd,2\dd$. The concentrated schedule omits an independent fair factor. Proposition~\ref{accuracy} gives the stated gap.
\end{proof}

\paragraph{Prediction of accuracy from the pooled error.}
Let $Z$ be any statistic of the sensory record invariant under the permutation of sites that maps one schedule to the other while discarding which reads belong to $Q$. This includes common precision weighting and any temporal filter applied to the resulting pooled errors. It excludes a record that retains the task labels or encodes them in location-specific weights. At two passes $Z$ has the same law in the two layouts. Thus every predictor $\widehat P(Z)$ has the same mean in both. By the triangle inequality its worst absolute bias across layouts is at least
\begin{equation}
 \frac{1}{4}\exp(-6\dd/\tau).
 \label{bias}
\end{equation}
For $\tau=10\dd$, the minimum bias in the worse of the two conditions is 13.72 percentage points. Increasing the number of training trials or using a nonlinear predictor cannot remove this bias. For instance, if the two conditions occur equally often, a classifier using $Z$ alone can do no better than chance in deciding whether all four items could be selected. The information lost here is the identity of the cued locations. This loss occurs even in the absence of any averaging over time.

\begin{figure}[!htbp]
\centering\includegraphics[width=\linewidth]{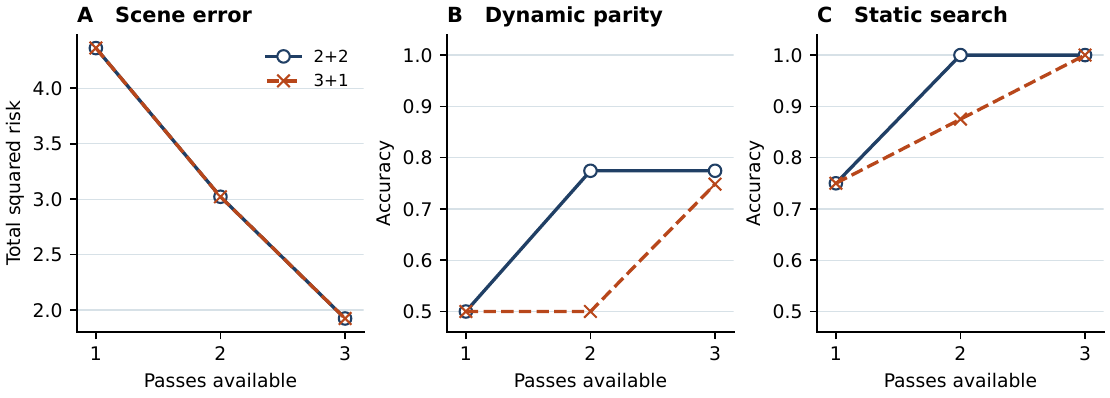}
\caption{Effect of the number of passes on performance for the $2+2$ (blue circles) and $3+1$ (red crosses) conditions. A. The total prediction risk for the six changing orientations is the same in both conditions. B. Accuracy of the parity judgment differs even after three passes since one of the orientations was sampled earlier in the $3+1$ condition. C. For a stationary target the difference in search accuracy disappears after three passes. Panel A refers to the changing stimuli in B.}
\label{fig:deadline}
\end{figure}

\paragraph{Information required to predict performance.}
For the search task we need to know how many of the cued locations have been examined (Eq.~\ref{searchacc}). For the comparison task, all four locations have been examined after three passes in both conditions. However, the sums of the ages of the four samples are $6\dd$ and $7\dd$, respectively. Thus, in addition to the number of locations examined, we need to take into account when they were examined. For equal rates of change and perfect measurements the sum of the ages is sufficient once all the locations have been sampled. For unequal rates we weight each age by $1/\tau_i$. In fact, a single number, $\prod_i r_i$, suffices for Eq.~\eqref{acc} if we put $r_i=0$ for an item that has not been sampled.

\section{Visual selection and variational free energy}\label{sec:fep}
\subsection{Two meanings of complexity}
We have seen that the overall prediction error can be the same for two displays although the accuracy of the observer differs. Would the same result hold if we considered variational free energy? Here we distinguish between prediction error, the variational free energy for a given observation and the expected free energy associated with a course of action \citep{cortical,process,friston}. We consider the selection of an action separately.

Let $S$ denote the orientations at the six locations at the end of a trial and $y$ the set of observations. We assume that the order and timing of selection, denoted by $\pi$, are known and that the likelihood takes into account the age of each sample. For a given posterior distribution $q$, the variational free energy is given by
\begin{equation}
 {\cal F}(q;y,\pi)=
 \underbrace{D_{\rm KL}(q(S)\Vert p(S\mid\pi))}_{\text{belief change}}
 -\underbrace{\E_q\ln p(y\mid S,\pi)}_{\text{expected log likelihood}} .
 \label{vf}
\end{equation}
The first term in Eq.~\eqref{vf} is often referred to as complexity. It gives the divergence of the posterior distribution from the prior distribution and is measured in nats. In the search task we have used the minimum number of passes $L$ as a measure of the time required for selection (Proposition~\ref{coverage}). Let us see how the two measures vary for the two conditions discussed above.

For clarity write $j(r)=\tfrac12[(1+r)\ln(1+r)+(1-r)\ln(1-r)]$, with $0\ln0=0$. At the exact posterior $q^*$, independence and symmetry give, for every possible report vector,
\begin{align}
 {\cal F}(q^*;y,\pi)&=-\ln p(y\mid\pi)=2D\ln 2,\\
 D_{\rm KL}(q^*\Vert p(S\mid\pi))&=2\sum_{\ell=1}^D j(\exp(-\ell\dd/\tau)).
 \label{kl}
\end{align}
Each observation has marginal probability $1/2$. Each posterior marginal for a read sign has probabilities $(1\pm\exp(-\ell\dd/\tau))/2$ in some order. The expressions follow by adding the independent contributions. The likelihood term in Eq.~\eqref{vf} must therefore agree as well. At two passes and $\tau=10\dd$, both layouts yield $2.77259$ nats of optimized free energy and $1.78192$ nats of belief change. Their relational accuracies are $0.77441$ and $0.50000$.

Thus, even if we calculate the minimum free energy for each trial separately, we obtain the same value for the two conditions. If we retain the identity of the locations, we can determine which of the cued items have been sampled. Equal values of free energy need not imply equal gradients, nor need the error signals at individual locations be identical. In order to explain the difference in performance, we need to specify which of these signals are available for comparison and when they become available.

\paragraph{Computational cost of obtaining the posterior distribution.}
\citet{demands} separate the computation of a prediction error from the prediction and the updating that surround it. The error can be computed in polynomial time. Prediction and hypothesis updating are NP-hard for unrestricted models, and revising a belief to minimize the error remains so when that error is arbitrarily small. The size of a prediction error is therefore a poor guide to the work that remains. Work on the complexity of Bayesian inference also cautions against inferring computational feasibility from the availability of an approximation \citep{ailment}. A short calculation illustrates the distinction. Suppose a uniform prior on $n$ signs and a noiseless observation that a specified set of constraints is satisfied. If exactly one assignment satisfies the constraints, the posterior is concentrated there, the expected log likelihood is zero and both the optimized free energy and the divergence are $n\ln2$. The constraints might fix each sign directly, in which case $n$ reads suffice. They might couple the signs through an invertible system of binary equations, which elimination solves in polynomial time. They might form a three-literal Boolean formula with a single satisfying assignment. Finding a solution that is promised to be unique is as hard as satisfiability itself under randomized reductions \citep{unique}, so a polynomial-time method would imply $\mathrm{NP}=\mathrm{RP}$. The three problems have the same optimized free energy and the same divergence. The identity records the prior mass of a solution on a logarithmic scale. Doubling the number of candidate states adds $\ln2$ nats, whatever it adds to the search. In the visual example we can go further because the allowed operations yield a sharp lower bound on the number of passes.

\section{Representation of the relation between stimuli}\label{representation}
\subsection{Information about individual orientations and their relation}
Let us consider the two line segments once again. If we know which orientation was sampled at each location, we can estimate the probability of each of the two orientations at the end of the trial. Since the stimuli change independently, the joint posterior distribution is the product of the two individual posterior distributions. Multiplying the conditional means gives us the information required for the comparison (Eq.~\ref{acc}).

Suppose we are told only that the two line segments were tilted in the same direction when sampled. Both could have been tilted to the left or both to the right. The two possibilities are equally likely. Thus, the comparison gives us information about the relation between the orientations, although we have gained no information about the direction of tilt of either line segment taken separately. We now consider what happens if the outcome of the comparison, $Z=\prod_iY_i$, and the sampling times are the only information passed on to the next stage. In one case the model represents the probability of the relation $R_T$ directly. In the other case the response has to be obtained from independent estimates of the individual orientations, with no separate access to $Z$ at the response stage.

A similar problem has been discussed in the context of active inference, where factorization is used to simplify the estimation of the posterior distribution \citep{generalised}. In the scene construction task of \citet{mirza}, the identity of a stimulus at a location depends on the scene category, the location and whether the scene has been reflected horizontally or vertically. Following the first saccade, one possible scene requires either a horizontal or a vertical reflection, but not both. When the probabilities of these events are estimated independently, the model rules out this scene prematurely. The authors discuss the possible role of functional segregation in such approximations, while questioning whether this particular approximation is used by the brain. In our example we can calculate the loss of information regarding the comparison as a function of the reliability of the observations.

Write $x_i=X_i(T)$ and $r(x)=\prod_i x_i$. For a symmetric report channel with error $0<\epsilon<1/2$,
\begin{equation}
 p(z\mid x)=\tfrac12[1+(1-2\epsilon)z\,r(x)],\qquad
 p(x\mid z)=2^{-k}[1+(1-2\epsilon)z\,r(x)].
 \label{posterior}
\end{equation}
The second expression follows from the assumption that all configurations are equally probable initially. The probability that the reported parity is correct is $1-\epsilon$. If we sum over either of the two orientations of any one item, the product term cancels out. Hence, for $k\ge2$, each orientation of an individual item still has a probability of $1/2$.

\input{diagrams/interfaces}
The three conditions are illustrated in Fig.~\ref{interfaces}. In the first two conditions we can calculate the probability of agreement exactly. In the third condition we try to recover the same probability from a product of distributions over the individual items.

\subsection{Factorization of the posterior distribution}
Let $q_m(x)=2^{-k}\prod_i(1+m_ix_i)$ with $-1\le m_i\le1$. For any finite log likelihood $\ell(x)$ write its expansion on the Boolean cube as
$\ell(x)=\sum_A\widehat\ell(A)\prod_{i\in A}x_i$, with coefficients given by uniform inner products \citep{boolean}. Independence gives
\begin{equation}
 {\cal F}(m)=\sum_i j(m_i)-\sum_A\widehat\ell(A)\prod_{i\in A}m_i .
 \label{mf}
\end{equation}
This approximation reduces the number of parameters required to represent the posterior distribution. As pointed out by \citet{demands}, assuming independence may exclude the very dependencies required to perform a cognitive task. Also, the time taken to obtain the best approximation depends on the interactions among the variables. Even for pairwise interactions, approximating the minimum product free energy to sufficient accuracy is NP-hard in general \citep{jain}. In the following analysis we make use of the particular form of the interaction in the parity task.

\begin{proposition}[Evidence without an initial update]\label{stationary}
If $\ell(-x)=\ell(x)$ then the uniform prior $m=0$ is stationary for Eq.~\eqref{mf}. If the log likelihood has no terms of orders one or two, this point is a strict local minimum.
\end{proposition}
\begin{proof}
Since $j'(m)=\operatorname{atanh}m$, the gradient at the origin has entries $-\widehat\ell(\{i\})$. Global sign reversal eliminates all odd orders. The diagonal of the Hessian at zero is one and the off-diagonal entries are $-\widehat\ell(\{i,j\})$. In the absence of terms of orders one and two the Hessian is the identity.
\end{proof}

Pairwise agreement and equality of all signs are invariant under global reversal. Odd-order parity is not, but for $k\ge3$ its log likelihood has only a constant and a term of degree $k$, so the second statement applies. Stationarity at exact symmetry is weaker than stability under perturbations.

\subsection{Effect of the reliability of the comparison}
In the absence of any information, the mean of each sign is zero. We can therefore ask when a set of nonzero means gives a lower free energy than the one obtained by setting all the means to zero. For Eq.~\eqref{posterior} let $\kappa=\tfrac12\ln[(1-\epsilon)/\epsilon]$. Subtracting the free energy at the origin, we get
\begin{equation}
 {\cal F}(m)-{\cal F}(0)=\sum_i j(m_i)-\kappa z\prod_i m_i .
 \label{relative}
\end{equation}
The pair case has the familiar mean-field Ising bifurcation \citep{plummer}. The dependence of the threshold on order matters when different routes produce reports of different ages.

\begin{proposition}[Critical reliability]\label{critical}
For $k\ge2$ define
\begin{equation}
 \kappa_k=\inf_{0<m\le1}\frac{k j(m)}{m^k},\qquad
 \epsilon_k=\frac1{1+\exp(2\kappa_k)} .
 \label{threshold}
\end{equation}
The uniform posterior is the unique global optimum for $\epsilon>\epsilon_k$. For $\epsilon<\epsilon_k$ it is strictly suboptimal. Moreover
\[
 \frac{1}{1+4^k}\le\epsilon_k\le\frac{1}{1+\exp(k)} .
\]
For $k=2$ the threshold is $\kappa_2=1$ with continuous onset. For $k>2$ a nonzero optimum ties the origin at the threshold.
\end{proposition}
\begin{proof}
Choose signs to match $z$ and put $g=(\prod_i|m_i|)^{1/k}$. Convexity and monotonicity of $j$ on $[0,1]$ imply
\[
 \sum_i j(m_i)\ge k j\!\left(k^{-1}\sum_i |m_i|\right)\ge k j(g).
\]
Equal magnitudes attain the bound without changing the product magnitude. A zero product can minimize at zero cost only if all means vanish. Thus strict improvement is equivalent to $k j(g)<\kappa g^k$ for some $g>0$. The bounds follow from $j(g)\ge g^2/2$, $g^k\le g^2$ and $j(1)=\ln2$.

For two items the infimum follows from $j(g)=g^2/2+O(g^4)$ and strict inequality $j(g)>g^2/2$ for $g>0$. The nonzero stationary equation is $\operatorname{atanh}g=\kappa g$, whose positive root tends to zero as $\kappa\downarrow1$. For $k>2$ the ratio diverges at zero and its derivative is positive near one. Its interior minimum satisfies $g\operatorname{atanh}g=k j(g)$. With $t=\operatorname{atanh}g$ the equation becomes
\[
 k\ln\cosh t-(k-1)t\tanh t=0.
\]
The derivative of the left side has the sign of $\sinh(2t)/(2t)-(k-1)$ for $t>0$. This strictly increasing expression changes sign once. The left side starts at zero, decreases and eventually diverges to positive infinity. Hence it has exactly one positive root. This gives a nonzero tie and proves the claim.
\end{proof}

\begin{table}[tbp]
\centering\small
\begin{tabular}{@{}rrrr@{}}
\toprule
Order $k$ & $\kappa_k$ & Critical error $\epsilon_k$ & Critical time per unit age\\
\midrule
2 & 1.00000 & 0.119203 & 3.67\\
3 & 2.01625 & 0.017421 & 28.20\\
4 & 2.75521 & 0.004028 & 123.63\\
5 & 3.46066 & 0.000986 & 506.83\\
6 & 4.15740 & 0.000245 & 2041.93\\
\bottomrule
\end{tabular}
\caption{Thresholds for the globally optimal product reconstruction. The final column is $1/[-\ln(1-2\epsilon_k)]$. Local optimization can remain at the prior even beyond this threshold.}
\label{thresholdtable}
\end{table}

\subsection{Effect of assigning the stimuli to different branches}
\begin{corollary}[A route-dependent threshold]\label{combined}
For complete independent reads as in Proposition~\ref{accuracy}, the pooled observation in Eq.~\eqref{posterior} has error $\epsilon_{\rm route}=(1-\prod_i r_i)/2$. With equal correlation times, perfect local measurements and latest feasible slots, the global product optimum strictly improves on the prior exactly when
\begin{equation}
 \tau>\tau_c=\frac{\dd\sum_j n_j(n_j+1)/2}{-\ln(1-2\epsilon_k)} .
 \label{combinedtime}
\end{equation}
\end{corollary}
\begin{proof}
Conditional on the terminal signs, the reported signs are independent, with means $r_ix_i$ by symmetry. Thus $\E[Z\mid x]=r(x)\prod_i r_i$. A binary distribution is determined by its mean, proving the report model. Substitute Eq.~\eqref{loads} into $\epsilon_{\rm route}<\epsilon_k$ and solve for $\tau$.
\end{proof}

\paragraph{Comparison of two orientations.}
For $\tau=10\dd$ and two passes, both stimuli can be selected in either condition. When the two stimuli are on separate branches, the sum of the ages is $2\dd$ and the probability of an incorrect comparison is 0.0906. When they are on the same branch the corresponding values are $3\dd$ and 0.1296. It is interesting to note that the critical probability of error for two items, 0.1192, lies between these two values.

\begin{table}[!htbp]
\centering\small
\begin{tabular}{@{}lrrrr@{}}
\toprule
Routes & Report error & Exact estimate & Factorized estimate & $\tau_c/\dd$\\
\midrule
Separate & 0.0906 & 0.909 & 0.678 & 7.34\\
Shared & 0.1296 & 0.870 & 0.500 & 11.02\\
\bottomrule
\end{tabular}
\caption{Probability assigned to the outcome of the comparison for two items at $\tau=10\dd$. Both items have been selected in both conditions. The last column gives the critical correlation time in units of one pass.}
\label{pairtable}
\end{table}

\begin{figure}[!htbp]
\centering\includegraphics[width=\linewidth]{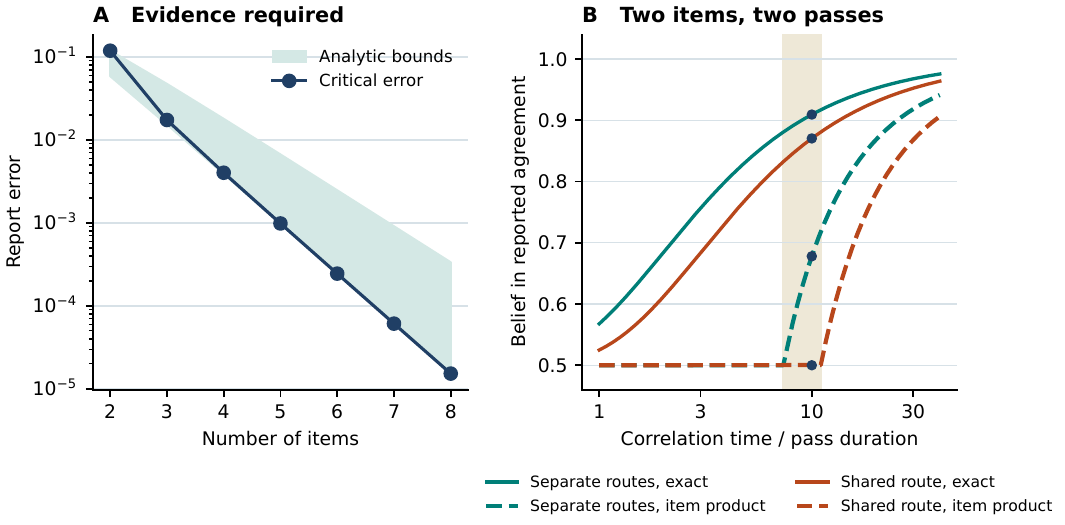}
\caption{Effect of the number of items and the correlation time on the factorized approximation. A. The critical error probability decreases exponentially with the number of items. B. For two items and two passes, solid lines indicate the exact probability assigned to the reported relation and dashed lines give the factorized estimate. In the shaded region the estimate exceeds 0.5 only for separate branches. In case of a tie we use the uniform distribution. Dots indicate the values at $\tau=10\dd$.}
\label{fig:factor}
\end{figure}

As shown in Table~\ref{pairtable}, the probability that the comparison is correct decreases from 0.909 to 0.870 when both stimuli are assigned to the same branch. With the factorized approximation, the corresponding decrease is from 0.678 to 0.500. In the latter condition, the model now assigns equal probabilities to the two responses. We obtain this difference between the two conditions over a range of correlation times (approximately $7.34\dd$ to $11.02\dd$, Fig.~\ref{fig:factor}B), keeping the rate of change and the accuracy of individual measurements the same across conditions.

\paragraph{Four items.}
For four items distributed equally over two branches, the sum of the ages is $6\dd$. When $\tau=10\dd$, the comparison is correct with probability 0.77441. The factorized approximation assigns a probability of 0.5 to each response. In this case the critical correlation time is $741.75\dd$. For a $3+1$ distribution and three passes, the sum of the ages increases to $7\dd$ and the critical correlation time increases to $865.38\dd$. If only two passes are allowed in the $3+1$ condition, one item cannot be selected. In this case the difficulty arises even before the comparison can be made.

The distinction between the probability assigned to a response and the proportion of correct responses is important here. For instance, in the first row of Table~\ref{pairtable}, an observer choosing the more probable response would make the same choice for probabilities of 0.678 and 0.909. In the second row, an observer relying entirely on the factorized distribution would have to guess. The observer could still respond accurately if the outcome of the comparison were available separately. This suggests that it would be useful to measure confidence along with accuracy.

\subsection{Effect of errors in orientation discrimination}\label{noise}
Let $e$ denote a common error probability per sign, distinct from the error $\epsilon$ of the pooled report. With independent flips and equal correlation times, put $A=\sum_i a_i$. Combining Propositions~\ref{accuracy} and~\ref{critical}, strict improvement over the uniform reconstruction requires and suffices that
\begin{equation}
 (1-2e)^k\exp(-A/\tau)>c_k,\qquad c_k=1-2\epsilon_k=\tanh\kappa_k .
 \label{noisybound}
\end{equation}
This follows by substituting the individual reliabilities into the pooled channel. For $A>0$ the condition can be written
\[
 e<\frac{1-(c_k\exp(A/\tau))^{1/k}}{2}.
\]
A nonpositive right side rules out even perfect local measurements. If $(1-2e)^k\le c_k$, no finite correlation time suffices. Otherwise the critical time is $A/\ln[(1-2e)^k/c_k]$. Thus poorer measurement can move the interval in which the layouts disagree, even when it leaves the schedule unchanged.

For two items $c_2=\tanh 1$. At $\tau=10\delta$ the critical error probability for an individual orientation is 0.017762 for separate branches. For the same branch, even perfect discrimination of the individual orientations is insufficient for the factorized estimate to exceed 0.5. For instance, with an error of 2\% at each location the exact probabilities are 0.877 and 0.841, whereas the factorized estimates are both 0.5. At this level of error we would have to increase $\tau/\delta$ to a value between approximately 10.49 and 15.73 to observe a difference between the factorized estimates. If the error at each location reaches approximately 6.37\%, no finite correlation time is sufficient for the factorized estimate to exceed 0.5.

\begin{figure}[!htbp]
\centering\includegraphics[width=.94\linewidth]{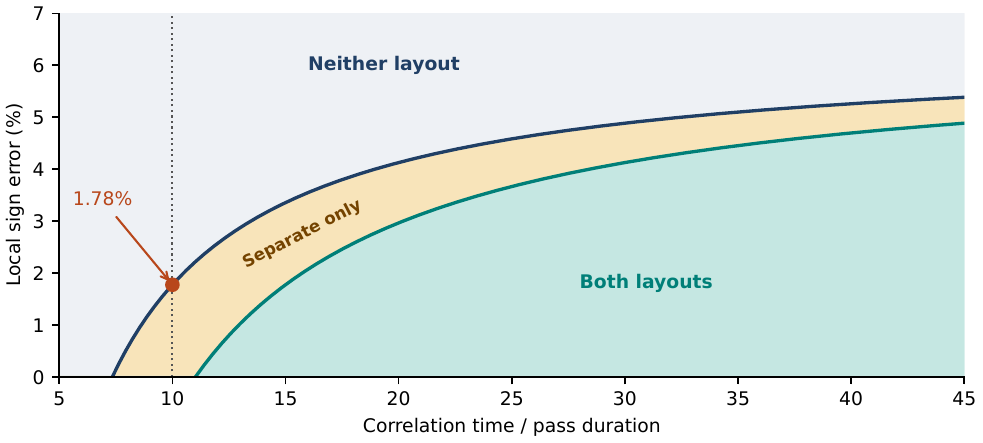}
\caption{Which layouts preserve a strict preference for the reported relation under optimal product reconstruction? The upper and lower boundaries use total ages $2\delta$ and $3\delta$ in Eq.~\eqref{noisybound}. Within the middle band, only separate routes retain a preference. The marked point is the separate-route boundary at $\tau=10\delta$. All regions assume complete reads and a known deadline.}
\label{noiseplot}
\end{figure}
Figure~\ref{noiseplot} shows why it is important to estimate the error in discriminating the individual orientations before selecting the rate of change of the stimuli. For a given error rate, the intermediate region gives the range of correlation times over which the approximation yields a preference for one response in only one of the two conditions. If the errors differ across locations, we replace $(1-2e)^k$ by $\prod_i(1-2\epsilon_i)$.

\subsection{Effect of the initial conditions on the iterative solution}
For sequential coordinate minimization the update is
\begin{equation}
 m_i\leftarrow\tanh\left(\kappa z\prod_{j\ne i}m_j\right).
 \label{update}
\end{equation}
For $k\ge3$ the origin remains a strict local minimum for every finite $\kappa$. Indeed if $\max_i|m_i|\le a$ and $\kappa a^{k-2}<1$, each updated magnitude is at most $\kappa a^{k-1}<a$. A full sweep contracts this box. This is a sufficient bound for convergence to zero. Initial conditions outside the box need not escape. Repeated conditionally independent, concordant reports add their log odds and shrink the guaranteed box. They do not remove local stability at finite strength.

\begin{table}[tbp]
\centering\small
\begin{tabular}{@{}rrrrrr@{}}
\toprule
$k$ & $1-\epsilon$ & Start half-width & Near zero & Mean belief & Global belief\\
\midrule
2 & 0.80 & 0.5 & 1.000 & 0.500 & 0.500\\
2 & 0.95 & 0.5 & 0.000 & 0.859 & 0.859\\
3 & 0.95 & 1.0 & 1.000 & 0.500 & 0.500\\
3 & 0.99 & 0.5 & 0.994 & 0.503 & 0.963\\
4 & 0.99 & 0.5 & 1.000 & 0.500 & 0.500\\
\bottomrule
\end{tabular}
\caption{Sequential updates on a positive report. For each row 20,000 starts are drawn independently and uniformly per coordinate from the stated symmetric interval. After 400 sweeps, near zero means $\max_i|m_i|<10^{-3}$. Beliefs refer to the reported parity. The exact belief is in the second column.}
\label{updates}
\end{table}

As can be seen from Table~\ref{updates}, the model can assign equal probabilities to the two responses for two different reasons. For three items and a reliability of 95\%, the minimum free energy is obtained when all the means are zero. At 99\% reliability the best factorized approximation assigns a probability of 0.963 to the reported parity. However, for the range of initial values used here, 99.4\% of the simulations ended close to zero. Also, a nonzero estimate for an individual orientation may be misleading since the two orientations of that item are equally probable in the exact solution.

\paragraph{Estimation of continuous variables.}
Consider a point estimate with objective $J(\mu)=\tfrac12\sum_i\mu_i^2+\tfrac12\Pi(z-\prod_i\mu_i)^2$ and $z=\pm1$. At zero the residual is nonzero but its derivative with respect to every item vanishes for $k\ge2$. The Hessian is the identity for $k\ge3$ and has eigenvalues $1\pm\Pi$ for a pair. Increasing precision cannot by itself create a first-order direction of change at exact symmetry. This is a local property of this particular prediction map, separate from the discrete posterior calculation.

\paragraph{Representing the relation directly.}
For a pair of line segments we need only one probability to represent whether they agree in orientation. Similarly, for $k$ items we can keep track of the product of the signs as each item is selected. Storing the probabilities of all $2^k$ configurations is unnecessary for this task. Other approximations to the joint distribution have also been proposed within the variational framework \citep{parr}. We next examine how the selection of the items depends on the information required for the task.

\section{Effect of the order of selection on performance}

Active inference has been used to model the processing of spatial relations over successive fixations \citep{mirza} and the selection of actions based on future beliefs \citep{sophisticated}. Here we consider two ways of evaluating an order of selection. We can measure the information obtained regarding the entire display or the information obtained regarding the relation between the cued stimuli. Let $S_T$ denote all the signs, including those of the distractors, at the end of the trial. Let $Y$ denote the observations for a given order of selection $\pi$. Putting $r_i=0$ for locations that have not been sampled, we obtain from independence and Proposition~\ref{accuracy}
\begin{align}
 J_{\rm scene}(\pi)&=I(S_T;Y\mid\pi)=\sum_i j(r_i),\\
 J_{\rm rel}(\pi)&=I(R_T;Y\mid\pi)=j\left(\prod_{i\in Q} r_i\right).
 \label{info}
\end{align}
In both cases we are interested in the display at time $T$. The first expression includes information about each location in the display. The second depends only on the product of the signs at the cued locations. All complete schedules have the same entropy for the observations.

In order to include the effect of a preference for a correct response, we use the following simplified form of negative expected free energy for a single decision,
\begin{equation}
 Q_H(\pi)=I(H;Y\mid\pi)+\beta P_{\rm rel}(\pi),
 \qquad H\in\{S_T,R_T\}.
 \label{score}
\end{equation}
Here $\beta\ge0$ determines the relative importance of a correct response. For preferred odds of success of $\exp(\beta)$, the second term gives the expected log preference up to a constant common to all the schedules. We assume that the observer chooses the more probable response after sampling the stimuli. The schedules are equally likely initially and the sampling costs are the same. We calculate the information once for the end of the trial. No feedback regarding the accuracy of the response is available during selection.

Equation~\eqref{score} allows us to compare the two measures of information for the same set of observations. We sum over the irrelevant states when calculating the probability of the relation. This comparison does not require us to simulate learning or the successive updates of a complete active inference model.

\subsection{Selection of relevant and irrelevant items}
We first allow the observer to assign priority to any of the locations, including those containing distractors. The order is fixed before the trial begins.

\begin{proposition}[Indifference to coverage]
With a common correlation time $\tau$, perfect measurements and $D$ distinct reads on each of $b$ disjoint branches, every such schedule has
\[
 J_{\rm scene}=b\sum_{\ell=1}^{D} j(e^{-\ell\dd/\tau}).
\]
\end{proposition}
\begin{proof}
Each branch supplies exactly one report of each age. Substitution in Eq.~\eqref{info} removes every site label. In contrast, a missing cued site sets the product in the second line to zero.
\end{proof}

For example, put sites $\{1,2,5\}$ and $\{3,4,6\}$ on separate branches, cue sites 1 through 4 and allow two passes. Each branch admits six ordered pairs, giving 36 schedules. At $\tau=10\dd$ all yield 1.78192 nats. Only four cover the cue and achieve accuracy 0.77441. The other 32 yield 0.5. Any positive weight on accuracy breaks the scene tie in favor of coverage.

Expected free energy is more usually computed by pairing each future outcome with the hidden state at the same time step \citep{mirza,generalised}. On that score a perfect read is worth $\ln 2$ whatever its site or rate. A read with error $\epsilon$ is worth $\ln2$ less the entropy of the error. All 36 schedules tie once more. The time-matched score is thus indifferent to coverage under weaker conditions than the terminal score, since it does not require equal rates. It is also indifferent to the age of the evidence. The terminal score used here at least registers age, and is in that respect the more favorable of the two to a relational task.

Return to the terminal score and let the two distractors persist longer, with $\tau=20\dd$ for those sites alone. Replacing a relevant read by a distractor gains 0.11267 nats in the older slot and 0.07668 in the younger one. The best scene score at $\beta=0$ therefore places a distractor first on both branches. It yields 2.00726 nats and chance accuracy. All incomplete schedules have the same accuracy, so only the best of them can compete with complete schedules. The crossover in Eq.~\eqref{score} is
\[
 \beta_*=\frac{2.00726-1.78192}{0.77441-0.5}\simeq 0.8212.
\]
Below this weight the scene score favors omission, at equality the two optima tie, and above it coverage wins. The relation score favors complete schedules throughout. This example relies on allowing a policy to spend a read on a distractor.

\paragraph{Cognitive effort and the number of passes.}
Divergence has also been proposed as a measure of mental effort. \citet{effort} define the effort of a mental action as the divergence between beliefs about policies in context and a habitual prior over them. The proposal concerns the experience of overriding a habit and is not offered as a count of operations. It is still worth asking whether it tracks the bound derived here. Take a uniform habit $h$ over the 36 schedules of each layout. Set $p(\pi)\propto\exp Q_{S_T}(\pi)$ with unit policy precision and calculate $D_{\rm KL}(p\Vert h)$ using Eq.~\eqref{score} with the scene target. At two passes and $\beta=2$ the balanced layout has an effort of $0.0195$ nats. In the concentrated layout no schedule can exceed chance, all scores are equal and effort is zero. At three passes both layouts can succeed. The concentrated one, which needs the third pass, is again assigned less effort ($0.0007$ against $0.0014$ nats). In this setting the measure reports how far the options differ in expected value. The number of passes a judgment needs is a separate quantity, and here the two are ordered in opposite directions.

We next consider a case in which both items have to be selected and the observer can vary only the order of selection.

\subsection{Order of selection for two stimuli changing at different rates}
\begin{proposition}[Opposed order preferences]\label{reversal}
Suppose two targets share a single route, with ages $\dd$ and $2\dd$, perfect measurements and $\tau_f<\tau_s$. Reading the fast target last uniquely maximizes relational accuracy. Define
\[
 d(\tau)=j(\exp(-\dd/\tau))-j(\exp(-2\dd/\tau)).
\]
The scene information prefers the opposite order whenever $d(\tau_f)<d(\tau_s)$. Such pairs exist for every finite $\tau_s>0$. The relation information always agrees with the accuracy ranking.
\end{proposition}
\begin{proof}
The accuracy ordering follows from Corollary~\ref{order}. The difference of the scene scores without preferences is $d(\tau_f)-d(\tau_s)$. Since $j$ increases strictly on $(0,1)$, $d(\tau_s)>0$ and $d(\tau_f)\to0$ as $\tau_f\downarrow0$. The relational ranking follows from the same monotonicity applied to the product. By continuity the reversal persists over an open range of parameters.
\end{proof}

If one of the two orientations changes very rapidly, even a late sample of this orientation may give us very little information about its final value. In this case we may gain more information about the display by sampling the slowly changing orientation last. However, accurate knowledge of one orientation alone is of little use in deciding whether the two orientations agree. For the comparison it is preferable to sample the rapidly changing orientation last. If we calculate the information at the time of sampling, both orders give $2\ln2$ and the choice depends only on the preference term.

\begin{table}[!htbp]
\centering\small
\begin{tabular}{@{}lrrrr@{}}
\toprule
Order & $J_{\rm scene}$ & $J_{\rm rel}$ & Exact accuracy & Simulated\\
\midrule
Slow then fast & 0.16730 & 0.00759 & 0.56152 & 0.56093\\
Fast then slow & 0.28670 & 0.00085 & 0.52058 & 0.51913\\
\bottomrule
\end{tabular}
\caption{Two equally costly orders at $(\tau_f,\tau_s)=(0.7,3)\dd$. Information is in nats. The program enumerates all 16 pairs of terminal states and observation vectors and separately simulates the evolving signs.}
\label{orders}
\end{table}

Write $\Delta$ for slow-then-fast minus fast-then-slow. In Table~\ref{orders}, $\Delta P_{\rm rel}=0.04094$ while $\Delta J_{\rm scene}=-0.11940$. Hence the scene score favors the less accurate order for
\[
 0\le\beta<\beta_c=-\Delta J_{\rm scene}/\Delta P_{\rm rel}
 \simeq 2.9161 .
\]
At equality the policies tie. Above it both scores agree. For the relation score both terms favor the same order even at weak preferences. Neither the information target nor the preference strength should be selected after inspecting the participant's choices.

\begin{figure}[!htbp]
\centering\includegraphics[width=\linewidth]{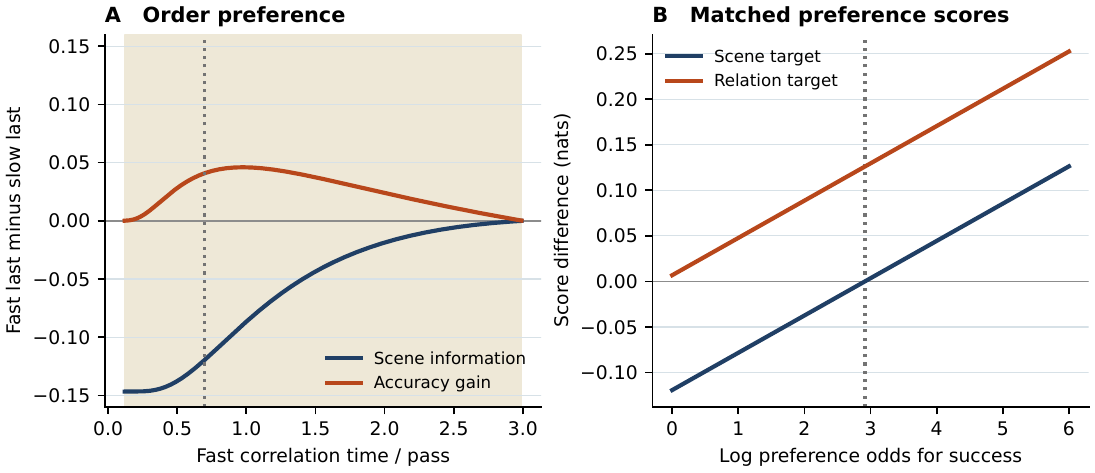}
\caption{Effect of varying the rates of change of the two orientations and the preference for a correct response. A. The longer correlation time is fixed at $3\dd$. The blue and orange curves indicate the differences in information and accuracy, respectively. At $\beta=1$ the difference in accuracy equals the contribution of preference in nats. In the shaded region the two measures favor different orders. The vertical line indicates the example discussed in the text. B. For the same example, the preferred order for the entire display changes at $\beta_c$.}
\label{policies}
\end{figure}

\section{Simulation results and controls}
\paragraph{Computational methods.}
The Python implementation uses NumPy for enumeration and simulation and Matplotlib for numerical figures. ChatGPT (OpenAI) assisted with writing and revising the simulation, plotting and verification code. The scripts compare enumerated probabilities with the analytic predictions, recompute the pair threshold over a grid of 101 correlation times and 41 error rates for each layout, and check Eq.~\eqref{timingcut} against the four possible separate-route schedules. The grid calculation compares the analytic boundary to a numerical solution of the product optimum. These checks test internal consistency under the assumptions of the model.

\paragraph{Calculation of accuracy for the six-item display.}
For each duration and each arrangement of the cued items, we considered all 64 possible configurations of the six orientations at the end of a trial and all $2^{2D}$ possible sets of observations. We obtained the likelihood by multiplying the individual transition probabilities. For each set of observations we calculated the posterior risk, the two terms in Eq.~\eqref{vf} and the probability of the more likely parity. For the search task we considered the target-absent condition and each of the four possible target locations separately. No parameters were fitted to behavioral or neural data.

\paragraph{Checks on representation and policy.}
For $n=6$, 10 and 14 the program generates one constraint problem of each kind described in Section~\ref{sec:fep}, enumerates all assignments and confirms the common value $n\ln2$. The critical values in Table~\ref{thresholdtable} are checked against a direct search over equal item beliefs, which Proposition~\ref{critical} shows to be sufficient. The time-matched epistemic value is obtained by filtering every report history for three signs with unequal rates, with perfect reads and with 10\% read error. It is the same for all six ordered pairs of sites.

\paragraph{Simulation of changes in orientation.}
At the beginning of each trial the two orientations at each location were equally probable and were assigned independently. We recorded the orientations at the selected locations at the beginning of each pass. The orientation at each location was then updated independently according to Eq.~\eqref{flip}. At the end of the trial we compared the product of the recorded signs with that of the signs present in the display. In this way we estimated accuracy independently of Eq.~\eqref{acc}.

\begin{table}[!htbp]
\centering
\begin{tabular}{@{}lrrrr@{}}
\toprule
Branch loads & Total age / $\dd$ & Exact & Simulated & Frozen, exact\\
\midrule
$4+0$ & 10 & 0.68394 & 0.68358 & 0.60095\\
$3+1$ & 7  & 0.74829 & 0.74929 & 0.60095\\
$2+2$ & 6  & 0.77441 & 0.77322 & 0.60095\\
\bottomrule
\end{tabular}
\caption{Accuracy for four items distributed across two branches with four passes and $\tau=10\dd$. In the frozen condition all the orientations were stored four passes prior to the response. The accuracy obtained in a common simulation of this condition was 0.60144.}
\label{layouts}
\end{table}

\paragraph{Numerical check.}
The largest absolute deviation from theory across the 24 order and 15 layout conditions was 0.00435 or less. Each of these routing conditions used 100,000 trials, giving a binomial standard error at most 0.00159. These deviations check the implementation under known assumptions. They provide no evidence that human vision uses the simulated routing rule.

\paragraph{Effect of varying the task.}
The sensitivity of a product to one missing factor is a standard feature of Boolean noise analysis \citep{boolean}. Consider three fair static signs and perfect access to two. For majority, observing equal signs resolves the answer and observing different signs leaves a fair guess. Accuracy is therefore $3/4$. For parity it is $1/2$. The code enumerates both. This distinction rules out an automatic generalization from parity order to the complexity of arbitrary relations.

\paragraph{Other visual relations.}
For a balanced Boolean target $f$ on the sign vector, expand $f(x)=\sum_A\widehat f(A)\prod_{i\in A}x_i$ under the uniform measure. Conditioning term by term gives
\begin{equation}
 \E[f(S_T)\mid Y]=\sum_A\widehat f(A)\prod_{i\in A}r_iY_i,
 \qquad
 \E\!\left[\E[f(S_T)\mid Y]^2\right]=
 \sum_A\widehat f(A)^2\prod_{i\in A} r_i^2 .
 \label{walsh}
\end{equation}
The second identity follows from orthogonality and gives explained variance under squared error. Classification accuracy instead uses the mean absolute conditional expectation. Equation~\eqref{walsh} indicates how to test whether the particular relations a task depends on, rather than the number of items alone, determine its sensitivity to routing. For three-sign majority, the singleton coefficients account for $3/4$ of the variance. For the indicator that two signs are both positive, the expansion $(1+x_1+x_2+x_1x_2)/4$ gives a singleton share of $2/3$ after centring. Parity of two or more signs has no singleton contribution. Thus a partially observed display can still be informative for other tasks.

\section{Experimental predictions}
The results of the simulations suggest a number of experiments. We first consider how performance on the search and comparison tasks would vary with presentation duration. We then consider a separate experiment in which the observer is given the outcome of a comparison and is asked to rate their confidence in the accuracy of the comparison.

\paragraph{Selection of stimulus locations.}
One way of identifying locations that may share a branch is to measure the interference in reporting the orientations of two simultaneously presented stimuli. We propose to measure this interference for different pairs of locations in a separate experiment, after estimating the error in reporting the orientation of a single stimulus at each location. We would equate eccentricity, spacing, contrast, crowding and response mapping across conditions. The grouping obtained from this experiment would be used to predict performance on the comparison task. Similarly, we would estimate the duration of a pass independently using a temporal order or masking task. If the grouping and the time estimates vary considerably across tasks, the proposed mapping of locations onto branches would have to be reconsidered.

\paragraph{Effect of presentation duration.}
Let us consider four locations, two on each branch. On a given trial two locations are cued, either on the same branch or on different branches. We would counterbalance the locations across conditions. In the search task, the target, when present, occurs at one of the two cued locations. In the comparison task the orientations change independently and the observer indicates whether the two line segments have the same orientation at the end of the trial. The duration of presentation would be varied randomly and indicated by a cue before the onset of the display.

For a duration corresponding to one pass, the model predicts search accuracies of $1$ and $3/4$ for different branches and the same branch, respectively. For the comparison task, performance on the same branch would be at chance. With two passes the difference between conditions should disappear for search, whereas a smaller difference should persist for the comparison of changing orientations.

We would first establish that the observers can use the duration cue. The sampling times could be verified in separate trials by restricting the visibility of each stimulus to a brief interval. In another block, the two durations would be equally probable and the duration cue would be omitted. Under the single-sample condition, we would then expect a reversal of the effect for the longer duration (Section~\ref{timing}).

Table~\ref{power} gives an estimate of the number of trials required to detect the difference between the two conditions. For a pair of stimuli and two passes, the difference is easiest to detect when $\tau$ is close to $3\dd$. Even in this case we would require approximately 600 trials per condition. For four items and three passes at $\tau=10\dd$ the corresponding estimate is about 4,200. For predicted proportions $p_1,p_2$ we rounded up $(1.960+0.842)^2\sum_i p_i(1-p_i)/(p_1-p_2)^2$, using the unrounded normal quantiles. These estimates assume independent trials and refer to a single comparison. For a repeated measures design, the power to detect an interaction would have to be estimated separately, using pilot estimates of individual differences, lapses and variability in sampling time. The value $\tau=3\dd$ is suitable for studying the effect of sampling time. It falls outside the intermediate region in Fig.~\ref{noiseplot}.

\begin{table}[!htbp]
\centering\small
\begin{tabular}{@{}lrrrrr@{}}
\toprule
Task & Passes & $\tau/\dd$ & Spread & Concentrated & Trials per layout\\
\midrule
Two cued items & 1 & 3 & 0.757 & 0.500 & 52\\
Two cued items & 2 & 3 & 0.757 & 0.684 & 594\\
Two cued items & 1 & 10 & 0.909 & 0.500 & 16\\
Two cued items & 2 & 10 & 0.909 & 0.870 & 1,010\\
\midrule
Four cued items & 2 & 10 & 0.774 & 0.500 & 45\\
Four cued items & 3 & 10 & 0.774 & 0.748 & 4,179\\
\bottomrule
\end{tabular}
\caption{Predicted accuracies and trials needed per layout for 80\% power in a two-sided 5\% test of two proportions, by normal approximation. ``Spread'' means separate routes for two items and $2+2$ for four. ``Concentrated'' means a shared route for two items and $3+1$ for four.}
\label{power}
\end{table}

\paragraph{Comparison of four stimuli.}
The same experiment can be extended to a display of six items with four cued locations. Following training on the parity task, the observers would be tested at durations corresponding to one, two and three passes. With one pass, neither condition allows all four items to be selected. The largest difference is predicted for two passes. With three passes, the small difference predicted by the model would be difficult to detect experimentally (Table~\ref{power}).

The duration of a pass may vary from one observer to another and even from trial to trial. For instance, a given presentation time may allow one observer to make two passes and another to make three. If the duration of a pass is constant within a trial, the probability of examining all cued locations by time $t$ is $\Pr(\dd\le t/L)$. Thus, the average performance may vary gradually with presentation time even though a given trial requires a minimum of $L$ passes. The distribution of $\dd$ can be estimated independently and used to average the predicted probabilities.

We could compare the predictions for new sets of locations using (i) the overall sensory error, (ii) the number of cued items selected and (iii) the number of cued items selected and the time at which they were sampled. For two stimuli the first measure predicts no difference between conditions. The second accounts for the difference at one pass and the third also accounts for the difference at two passes. Consistently better performance for the same branch at one pass, or above-chance agreement judgments when only one of two independent orientations was available, would be difficult to explain with the model. Similarly, if a feature detector signals the presence of the target prior to selection, our assumption regarding the search task would no longer hold.

\paragraph{Effect of the order of presentation.}
Consider two line segments whose orientations change independently at different rates. Each stimulus is visible only during a brief interval. By interchanging the two stimuli, we can vary the order of sampling while keeping the two intervals and the time of response fixed. The observer would indicate whether the orientations agree at the end of the trial. The final orientations would be recorded by the program and would be unavailable to the observer during the response. We would expect better performance when the rapidly changing stimulus is seen last. On interchanging the rates, the preferred order should reverse. For equal rates there should be no difference. Since the order is imposed by the experimenter, this experiment tests the effect of sampling time alone.

\paragraph{Choice of the first stimulus.}
We can also allow the observer to decide which of the two stimuli to examine first. The strength of preference for a correct response can be estimated independently from choices with known probabilities of success, specifying in advance how rewards are converted to log odds. For a fixed softmax sensitivity $\lambda>0$, the probability of selecting the slowly changing stimulus first is $[1+\exp(-\lambda\Delta Q_H)]^{-1}$. We could compare the likelihoods of the observed choices on independent trials for the two information measures, accuracy alone and a fixed preference for one order. When the predictions have the same rank order, the preferred sequence alone may be insufficient to distinguish the models. Motor costs should be counterbalanced and actual sampling times recorded.

\paragraph{Effect of storing the display.}
For four cued items, we can compare the $4+0$, $3+1$ and $2+2$ conditions at a fixed presentation duration. In one case the orientation is sampled from the changing display. In the other case all samples are obtained from the same stored frame while the stimuli continue to change out of view. If the difference persists in the latter case even when all four items are sampled, we would have to consider other factors such as interference following encoding. A binomial model of trial accuracy with variation across observers and stimuli would allow us to include conditions in which performance is close to chance.

\paragraph{Confidence in the comparison.}
In the experiments discussed so far, observers have access to the individual orientations. In order to study the effect of representing a relation independently of the individual stimuli, we could train the observers to associate a symbol with the outcome of the comparison. On some trials the symbol would be the only information available. We would vary the reliability of the symbol and measure the probability assigned by the observer to the indicated outcome, using a proper scoring rule. On separate trials we would ask for the orientation of an individual stimulus.

An observer can be quite confident about the agreement of two orientations and still be at chance in reporting either orientation. If the observer represents the relation directly, the reported probability should follow the independently measured reliability of the symbol. For the best factorized approximation, the probability should remain at 0.5 until reliability exceeds approximately 88.1\% for two items. Beyond this value the probability increases continuously for two items and shows a discontinuous change at the corresponding threshold for $k>2$. A choice between two alternatives alone would not reveal the extent of this change. This experiment concerns how a given comparison is represented. It cannot establish how the comparison was made in the first place.

\paragraph{Effect of initial conditions.}
For three stimuli, the simulations suggest that we should also vary the initial estimates of the orientations. For instance, observers could be asked to give preliminary ratings starting from randomly assigned values which they know are unrelated to the stimuli. These values would be removed before presenting a symbol with 99\% reliability. We would vary the magnitude of the initial values and counterbalance the sign of their product relative to the symbol. The final probability assigned to the indicated outcome is independent of the starting values for the global solution. For the iterative solution it may depend on both their magnitude and sign. We would also measure the perceived reliability of the symbol separately. Since the starting values may influence the prior probabilities themselves, an effect of the initial ratings would admit more than one explanation.

\paragraph{Alternative models.}
For a serial model sampling one item at a time in the same order irrespective of grouping, the ages of the samples would be the same across conditions. A model sampling all locations simultaneously would also predict no effect of grouping. On the other hand, if we were to fit a separate sampling time for every location in every condition, we could reproduce the results without assuming any particular hierarchy. The usefulness of the proposed grouping therefore depends on how well it predicts the sampling times for new displays.

\section{Discussion}
In the present work, we have studied the effect of visual selection on the comparison of two or more stimuli. We started with a simple question. If an observer can discriminate the orientation of each of two line segments accurately, would the observer also be able to indicate whether the two line segments are tilted in the same direction? Our results suggest that this would depend on the time available for selecting the two stimuli and on the rate at which their orientations change.

In the search task, increasing the presentation duration from one to two passes allows the observer to examine both cued locations even when they are on the same branch. For stationary stimuli this eliminates the difference between the two conditions. For changing stimuli, by the time the second item is selected, the orientation of the first item may have changed. Thus, even when the same number of items has been selected, a difference in performance can persist. Interestingly, when the duration is unpredictable and each item can be sampled only once, the order of performance can be reversed on the longer trials.

A second finding concerns the representation of the comparison. Let us consider two parallel line segments. If one is tilted to the left, so is the other. An observer who knows that the lines are parallel may be unable to specify the direction of tilt of either line. Assigning equal probabilities to the two orientations of each line is quite appropriate in this case. However, if we multiply these probabilities, we assign the same probability to parallel and nonparallel lines. The information regarding the relation between the two lines is lost.

In our model the extent of this loss depends on the reliability of the comparison. As shown in Table~\ref{pairtable}, a decrease of about four percentage points in the probability of a correct comparison is sufficient, under the conditions studied, to bring the factorized estimate down to chance from 0.678. This effect depends on the information available at the stage at which the approximation is made. When the two individual observations are available, the independent estimates give the exact result. When only their product is available, the orientations become conditionally dependent. In addition, for three or more items an iterative procedure may fail to reach the best approximation even when such an approximation favors one of the responses.

\subsection{Implications for accounts based on free energy minimization}
The question raised by \citet{rooij} regarding the tractability of a cognitive process can also be asked in the context of an individual trial. As pointed out by \citet{search}, the information available regarding a target affects the complexity of visual search. In our example the observer is told which items to compare. Even under this condition, the minimum time required for the comparison varies with the distribution of the cued items over the branches of the hierarchy.

How much of this difference can we account for by minimizing free energy? If we use the exact posterior distribution, we retain the dependencies among the variables. However, the minimum value of free energy gives us little information regarding the time taken to obtain this distribution. As discussed by \citet{ailment} and \citet{demands}, the computation may be intractable in the general case. If we simplify the computation by assuming independence, we may lose information regarding the very relation that the observer is required to report. The example discussed by \citet{mirza} illustrates a similar difficulty in identifying a scene.

For the particular task considered here there is a simple way of avoiding this difficulty. We can include a variable indicating whether the two orientations agree. We can also specify the locations to be selected, the branches to which they belong and the time taken for selection. Such specifications are quite consistent with a generative model of the task \citep{generalised}. However, we would still have to explain how a particular pair of stimuli was selected for comparison and why the selection took longer in one condition than in the other.

\citet{demands} have suggested that the tractability of Bayesian inference depends on the properties of the causal model used by the system. In the present case we can identify some of these properties and measure their effects separately. The distribution of items across branches determines the number of passes, the sampling times determine the reliability of the comparison, and the representation of the individual items determines how much of this information is available at the time of response.

Our results suggest that minimization of free energy by itself is insufficient to explain the difference in performance across the two conditions. A model based on free energy minimization could account for this difference if it specified how the relevant items were selected and how the information regarding their orientations was combined. One way of evaluating such a model would be to see whether it predicts the grouping of locations and the time required for selection independently of the comparison data.

\subsection{Limitations of the model}
We have assumed that only one item can be selected on a branch during a pass and that the priority of an item is independent of its orientation. A mechanism that detects a particular feature before selection or computes a relation locally would change the predictions. We have also assumed that the duration of a pass is fixed within a trial. Averaging over observers with different processing times can obscure the minimum number of passes required by an individual observer.

With fixed priorities we can determine the entire order of selection in advance. Thus, the behavioral results predicted here could also be obtained by specifying the sampling times directly. It would be interesting to study how these times vary with the number and spatial distribution of distractors in a recurrent network. This would allow us to compare the time course of selection obtained from the network with that estimated independently from the behavioral task.

\section{Conclusion}
In order to compare two stimuli, the visual system has to select the relevant features while they are still informative about the stimuli at the time of comparison. We have shown that the time required for this process can vary even when the number of stimuli and the overall prediction error remain the same.

The example of two line segments also illustrates why it is useful to distinguish between the representation of individual features and the representation of their relation. We can tell that two lines are parallel without being able to specify the orientation of either line. A computational account of this judgment has to explain how this information is obtained and retained.

\paragraph{Reproducibility.}
Running \texttt{python run\_all.py} reproduces the five numerical figures, the numerical results and the checks of the analytic results, including exhaustive schedule comparisons, coordinate updates, constraint problems, policy divergences and trial numbers. All quantities are synthetic. No human or animal data were used.

\setlength{\bibsep}{3pt}

\end{document}

%% file: diagrams/routes.tex
\begin{figure}[!htbp]
\centering
\begin{tikzpicture}[x=1cm,y=1cm,font=\small\sffamily,
slot/.style={draw=ink,rounded corners=2pt,minimum width=1.64cm,minimum height=.72cm},
target/.style={slot,fill=sea!12,text=sea!75!black},
other/.style={slot,draw=black!30,text=black!60,fill=black!3}]
\foreach \x/\titletext/\ages in {0/Separate routes/2,7.3/Shared route/3}{
\begin{scope}[xshift=\x cm]
\node[font=\bfseries\sffamily,text=ink] at (3.4,1.4) {\titletext};
\node at (2.4,.75) {Pass 1};
\node at (4.5,.75) {Pass 2};
\foreach \y/\branch in {0/1,-1/2}{
\node[anchor=east] at (1.45,\y) {Branch \branch};
\draw[->,ink] (3.25,\y)--(3.62,\y);}
\node[target] at (4.5,0) {$Y_2$};
\node[other] at (2.4,-1) {Filler};
\ifnum\ages=2
\node[other] at (2.4,0) {Filler};
\node[target] at (4.5,-1) {$Y_1$};
\else
\node[target] at (2.4,0) {$Y_1$};
\node[other] at (4.5,-1) {Filler};
\fi
\draw[thick,ink] (5.62,.45)--(5.62,-1.45);
\node[right] at (5.62,-.5) {$T$};
\node[text=ink] at (3.4,-1.97) {Total age $=\ages\delta$};
\end{scope}}
\end{tikzpicture}
\caption{Illustration of the selection of two cued stimuli in two passes. The orientations are sampled at the beginning of each pass. When the two stimuli are on the same branch, the orientation of one stimulus has to be sampled in the first pass. A filler is an item at an uncued location. Diagram prepared with assistance from ChatGPT (OpenAI).}
\label{routesdiagram}
\end{figure}

%% file: diagrams/interfaces.tex
\begin{figure}[!htbp]
\centering
\begin{tikzpicture}[font=\sffamily\small,
box/.style={draw=ink,rounded corners=3pt,align=center,minimum height=1.04cm,text width=3.45cm,fill=ink!4},
arr/.style={->,thick,ink}]
\node[box] (y) at (0,0) {Individual samples\\$Y_1,\ldots,Y_k$};
\node[box] (z) at (0,-1.95) {Comparison\\$Z=\prod_i Y_i$};
\node[box] (i) at (5,0) {Independent signs\\$\prod_i p(x_i\mid Y_i)$};
\node[box,fill=sea!10] (r) at (5,-1.95) {Explicit relation\\$p(R_T\mid Z)$};
\node[box,fill=orange!12] (q) at (5,-3.9) {Reconstructed signs\\$\prod_i q_i(x_i\mid Z)$};
\node[box] (a) at (10,0) {Exact estimate\\$0.909$};
\node[box,fill=sea!10] (b) at (10,-1.95) {Exact estimate\\$0.909$};
\node[box,fill=orange!12] (c) at (10,-3.9) {Factorized estimate\\$0.678$};
\draw[arr] (y)--(i);\draw[arr] (i)--(a);
\draw[arr] (y)--(z);\draw[arr] (z)--(r);\draw[arr] (r)--(b);
\draw[arr] (z)|-(q);\draw[arr] (q)--(c);
\end{tikzpicture}
\caption{Probability assigned to the outcome of a comparison of two orientations on separate branches ($\tau=10\delta$). The individual orientations are available in the first case. In the other two cases only the result of the comparison and its reliability are available. The probability decreases from 0.909 to 0.678 when we try to recover the relation from independent estimates of the two orientations. Diagram prepared with assistance from ChatGPT (OpenAI).}
\label{interfaces}
\end{figure}